\documentclass[twocolumn,apj,numberedappendix,twocolappendix]{openjournal}
\usepackage{xcolor}
\usepackage{textgreek}
\usepackage{enumitem}
\usepackage[utf8]{inputenc}
\usepackage[english]{babel}

\usepackage{hyperref}
\hypersetup{
    unicode, 
    colorlinks=true,
    linkcolor=linkcolor,
    citecolor=linkcolor,
    filecolor=linkcolor,
    urlcolor=linkcolor,
}
\usepackage{color,colortbl}
\definecolor{linkcolor}{rgb}{0.0,0.3,0.5}
\usepackage{tensind}
\tensordelimiter{?}
\DeclareGraphicsExtensions{.bmp,.png,.jpg,.pdf}
\usepackage{verbatim}
\usepackage[normalem]{ulem}
\usepackage{orcidlink}
\usepackage{soul}
\usepackage{multirow}
\usepackage[nostyles]{glossaries}

\graphicspath{ {./Figures/} }

\usepackage{newtxtext,newtxmath}
\usepackage[T1]{fontenc}
\usepackage{graphicx}	% Including figure files
\usepackage{amsmath, amssymb, graphicx, color}
\usepackage{xspace}

\glsdisablehyper
\newacronym{VMS}{VMS}{very massive star}
\newacronym{HD}{HD}{Humphreys-Davidson}
\newacronym{HR}{HR}{Hertzsprung-Russell}

\newacronym{MS}{MS}{main-sequence}
\newacronym{ZAMS}{ZAMS}{zero-age main-sequence}
\newacronym{TAMS}{TAMS}{terminal-age main-sequence}
\newacronym{HG}{HG}{Hertzprung-gap}
\newacronym{CHeB}{CHeB}{core-helium burning}
\newacronym{AGB}{AGB}{asymptotic giant branch}
\newacronym{RGB}{RGB}{red giant branch}
\newacronym{BSG}{BSG}{blue supergiant}
\newacronym{YSG}{YSG}{yellow supergiant}
\newacronym{RSG}{RSG}{red supergiant}
\newacronym{WR}{WR}{Wolf-Rayet}
\newacronym{LBV}{LBV}{luminous blue variable}
\newacronym{BH}{BH}{black hole}
\newacronym{BBH}{BBH}{binary black hole}

\newacronym{RLOF}{RLOF}{Roche-lobe overflow}

\newacronym{PPISN}{PPISN}{pulsational pair-instability supernova}
\newacronym{PISN}{PISN}{pair-instability supernova}

\newacronym{LVK}{LVK}{LIGO/Virgo/KAGRA}
\newacronym{GW}{GW}{gravitational wave}

\newacronym{MW}{MW}{Milky Way}
\newacronym{LMC}{LMC}{Large Magellanic Cloud}
\newacronym{SMC}{SMC}{Small Magellanic Cloud}

\newacronym{Mdot}{$\dot M$}{mass-loss rates}

\newacronym{NSCs}{NSCs}{nuclear star clusters}
\newacronym{YSCs}{YSCs}{young star clusters}
\newacronym{GCs}{GCs}{globular clusters}

\newacronym{LLM}{LLM}{Large Language Model}

\newacronym{SPH}{SPH}{smoothed-particle hydrodynamics}

\newacronym{hcp}{hcp}{hexagonal close-packed}
\newacronym{CE}{CE}{common envelope}
\newacronym{CEE}{CEE}{common envelope evolution}
\newacronym{MHD}{MHD}{magnetohydrodynamical}

\newacronym{BSS}{BSS}{blue straggler star}
\newacronym{IMBH}{IMBH}{intermediate-mass black hole}

\newacronym{ES}{ES}{entropy sorting}

\newcommand{\stsm}{\textsc{StarSmasher}\xspace}
\newcommand{\mesa}{\textsc{mesa}\xspace}
\newcommand{\msun}{$\mathrm{M}_\odot$\xspace}

\begin{document}

\title{Enhanced Mass Loss in Off-Axis Stellar Collisions\\ Involving Terminal-Age Main-Sequence Stars}

\author{Julian Leon Saling\orcidlink{0009-0002-1184-5618}}
\email{julian.saling@stud.uni-heidelberg.de}
\author{Michela Mapelli\orcidlink{0000-0001-8799-2548}}
\email{mapelli@uni-heidelberg.de}
\author{M. Paola Vaccaro\orcidlink{0000-0003-3776-9246}}
\email{mariapaolavaccaro@gmail.com}
\author{Irene Paulus\orcidlink{0009-0000-0550-4505}}
\email{ab324@uni-heidelberg.de}

\affiliation{Institut f{\"u}r Theoretische Astrophysik, ZAH, Universit{\"a}t Heidelberg, Albert-Ueberle-Stra{\ss}e 2, D-69120, Heidelberg, Germany} 
\affiliation{Interdisziplin{\"a}res Zentrum f{\"u}r Wissenschaftliches Rechnen, Universit{\"a}t Heidelberg, Heidelberg, Germany}

% \author{ET AL  \orcidlink{0000-0000-0000-0000}}
% % \email{author2@you.com}

\begin{abstract}

Stellar collisions are frequent in dense star clusters and may produce blue stragglers and intermediate-mass black hole progenitors. $N$-body cluster simulations usually treat these events with sticky-sphere approximations or fitting formulae calibrated on collisions between low-mass main-sequence stars, and the mass loss from collisions involving massive, evolved stars is poorly constrained. We present high-resolution smoothed-particle hydrodynamics (SPH) simulations
of collisions of a $60\,\mathrm{M}_\odot$ primary at zero-age (ZAMS) or terminal-age (TAMS) main sequence with secondaries of the same age. We explore mass ratios $0.2\leq q\leq1$ (ZAMS) and $0.01\leq q\leq0.6$ (TAMS) in head-on and off-axis (with impact parameter $\xi=0.2$) parabolic encounters. We find that ZAMS collisions eject less than 5\% of the total mass, consistent with established semi-analytical prescriptions for mass loss. In contrast, off-axis collisions with TAMS primaries behave very differently, unbinding up to $\sim 24\%$ of the total stellar mass in collisions with low-mass companions ($q\simeq0.2$), up to a factor of $\sim20$ more than predicted by previous semi-analytical formulas. Existing prescriptions severely underestimate the mass loss of these off-axis encounters, and fail at describing its trend with $q$. This enhanced mass loss proceeds in two phases: repeated close encounters, each dynamically ejecting material from the system, followed by a gradual mass loss phase after coalescence, likely sustained by rotation, angular momentum transport, and thermal pressure support from spiral shock heating. The remnants of TAMS-primary collisions have extended envelopes and rotate up to $60\%$ of the critical velocity in their central regions. 
\end{abstract}

% Write your keywords here

\maketitle

\section{Introduction}

Mergers and collisions of stars are a common outcome of both isolated binary star evolution \citep{Sana_2012, deMink_2013} and dynamical encounters in dense stellar environments  \citep{PortegiesZwart1999,PortegiesZwart_2000}.
Traditionally, the encounter between two previously unbound stars is referred to as a \textit{collision}, whereas the coalescence of two stars  in a binary system is called a \textit{merger} \citep[e.g.,][]{Vynatheya_2025, Schneider_2025}.

Most binary stars and higher-order multiples are expected to interact with each other throughout their lives. 
Radial expansion during stellar evolution can drive mass transfer once a star overfills its Roche lobe, and can bring the stars into contact. 
Orbital decay may also be driven by tides or other mechanisms. In the event of a contact phase, a binary system can either merge directly into a single, more massive star, or enter a common-envelope phase, which ultimately may result in a merger \citep{Ivanova_2013, Roepke_DeMarco_2023}.

Aside from binary star evolution, another way to bring stars into contact is through direct collisions. In dense stellar environments, such as young, globular, and nuclear star clusters,
collisions are expected to occur frequently, and their likelihood is further increased by cluster dynamical processes, such as mass segregation \citep{Spitzer_1987}.

The collision of two stars can have profound implications and lead to a variety of outcomes, depending on the masses of the stars involved and their evolutionary stages. The collision of two main-sequence stars is expected to lead to a rejuvenated merger product whose structure resembles that of a single star \citep[e.g.,][]{hellings1983, braun_langer_1995, Schneider_2016}. However, it may be observable as a blue straggler star in star clusters, where it appears younger than the surrounding coeval cluster population \citep{HillsDay1976, Sills1997, Sills2001}.
Collisions in which the primary is a more evolved star with a well-developed helium core may produce more peculiar remnants when the collision happens with a less evolved, main-sequence companion. 
 
For instance, such collisions may result in a long-lived blue supergiant phase, offering a possible explanation for 
blue-supergiant supernova progenitors such as SN1987A \citep{Podsiadlowski_1992,Vanbeveren_2013}. Additionally, they may play a role in explaining the existence of black holes with masses in the
pair-instability mass gap \citep{diCarlo_2019,diCarlo_2020,Renzo_2020,Costa_2022}. 
In sufficiently dense star clusters, collision products themselves may undergo further collisions, potentially leading to a runaway collision process and the formation of a very massive star \citep{PortegiesZwart1999,Gurkan_2004,Freitag_2006,Giersz_2015,Mapelli_2016}. Such a star may then collapse into an intermediate-mass black hole with mass between $\sim{10^2 -10^4}\,{}{\rm M}_\odot$ \citep{PortegiesZwart_2004}, bridging the gap between stellar-mass and supermassive black holes \citep{Greene2020}. The efficiency of such runaway collisions  might be crucial to explaining the formation of supermassive black holes already at redshift $z\geq{}9$ \citep{Reinoso_2023,Rantala_2025, Rantala_2026, Vergara_2026}, as indicated by \textit{James Webb Space Telescope} observations \citep{Goulding_2023,Maiolino_2024,Maiolino_2024b,Matthee_2024,Naidu_2026,Maiolino_2026}.

All possible outcomes of collisions strongly depend on the mass unbound in the process. Despite this, the parameter space governing collisions remains incompletely explored, and prior hydrodynamical simulations have often been limited in resolution due to the high computational cost \citep[e.g.,][]{Benz_Hills_1987, Benz_Hills_1992, Lai_Rasio_Shapiro_1993, Lombardi1996}. Consequently, the treatment of collisions in $N$-body simulations studying the dynamical evolution of star clusters remains approximate: many $N$-body codes still rely on a simple \textit{sticky sphere} 
approximation, assuming no mass loss, or using fitting formulas such as the one derived by \citet{Lombardi_2002} and adapted by \citet{Glebbeek_2013}. While these formulas were based on \gls{SPH} simulations, the \citet{Lombardi_2002} prescription was primarily calibrated for low-mass main-sequence stars and may not account for structural peculiarities of massive, evolved stars with extended envelopes. Beyond analytical prescriptions, recent efforts have been made to train machine learning models on large grids of SPH collision simulations 
(\citealp{Rose_2026}; \textsc{collAIder}, \citealp{Prieto2026}).

 \citet{Ballone_2023} showed that the mass loss in their head-on collisions of a core-helium burning star with a main-sequence companion agrees with the predictions by \citet{Lombardi_2002}, but the outcome may differ significantly at non-zero impact parameter. More recently, \citet{Ryu2025} and \citet{Vynatheya_2025} performed high-resolution \gls{MHD} simulations of main-sequence collisions and mergers, with \citet{Vynatheya_2025} finding that more than 97\% of the total mass remains bound even at moderate impact parameters. This study, however, is restricted to unevolved primaries, leaving open the question about mass loss in collisions involving more massive, evolved stars.

Here, we perform high-resolution SPH  simulations of collisions between massive stars. By performing parabolic collisions at different evolutionary stages of the primaries, and varying mass ratios and impact parameters, we aim to quantify the mass loss and its dependence on the structure of the stars as well as the properties of the collision. We find that for evolved primaries at \gls{TAMS} and relatively low mass secondaries, up to $\sim{24}$\% of the total mass of the system can be ejected. 

The manuscript is organized as follows. 
In Section~\ref{sec:methods} we will describe the stellar profiles used for the collision as well as the SPH code we use, \stsm. We present the results of our simulations in Section ~\ref{sec:results} and compare the obtained mass loss values to established analytical prescriptions in Section ~\ref{sec:discussion}. Section ~\ref{sec:conclusion} summarizes our results.

\section{Methods}\label{sec:methods}

For setting up our collision simulations, we use the following approach. We first use the stellar evolution code \mesa to obtain realistic 1-dimensional (1D) profiles of the colliding stars. These 1D profiles are then mapped onto SPH particles in 3D and relaxed to find hydrostatic equilibrium, using the built-in relaxation routine of \stsm. Finally, the relaxed stars are placed onto parabolic orbits and collided in \stsm. At every simulation output, we determine the unbound mass, i.e., the total mass of particles with positive specific energy. Below, we describe in detail the stellar profiles from \mesa, the specifications of \stsm, and our determination of mass loss.

\subsection{MESA Stellar Profiles}

The stellar profiles we use for this work are obtained with the stellar evolution code \mesa \citep[Version r12115;][]{Paxton_2011, Paxton_2013, Paxton_2015, Paxton_2018, Paxton_2019}. Nuclear reactions are treated using the standard network \textsc{basic.net} of \mesa. Convection is treated with the Ledoux criterion, a mixing-length parameter $\alpha_\mathrm{MLT}$ of 1.5 and a semi-convective diffusion coefficient $\alpha_\mathrm{SC}$ of 1, with convective core overshooting of $f_\mathrm{ov} = 0.0345$. All stars are non-rotating, and taken at a metallicity of $Z = 0.0002$, as in \citet{Ballone_2023}.
Stellar winds are treated following \citet{Boco_2025}.
The primaries of our collisions have an initial mass of $60$ \msun and are considered at two evolutionary stages: \gls{ZAMS}, the point where $L_\mathrm{nuc}/L \geq 0.99$ and \gls{TAMS}, defined as the point where the central hydrogen fraction $X_ \mathrm{H}$ drops below $10^{-6}$. The secondaries are evolved with the same physics up to the same age as the primary. For the \gls{ZAMS} primaries we use mass ratios $q=M_2/M_1=0.2$, $0.4$, $0.6$, $0.8$ and $1.0$, and for the \gls{TAMS} primaries $q=0.01$, $0.1$, $0.2$, $0.4$ and $0.6$. The \mesa profiles are compared with the relaxed \gls{SPH} profiles in Appendix~\ref{app:relax}.

\subsection{Hydrodynamics: StarSmasher}

The collision simulations are performed using the \gls{SPH} code \stsm\footnote{Available at \url{https://github.com/jalombar/starsmasher}} \citep{Rasio_91_thesis, Gaburov2010b}, a Lagrangian hydrodynamics code specifically designed for stellar collision simulations.
In \stsm, the SPH equations of motion are derived following a variational approach \citep{Springel_Hernquist_2002, Lombardi_2006}, ensuring that energy, momentum and angular momentum are simultaneously conserved, and that entropy is conserved in the absence of shocks. Shocks are handled through an artificial viscosity term coupled with a Balsara-type switch \citep{Balsara1995} to suppress unphysical inter-particle penetration.
Gravitational forces between all particle pairs are computed via direct summation on NVIDIA GPUs \citep{Gaburov_GPU}, providing higher accuracy in energy and angular momentum conservation than tree-based methods, but at a greater computational cost. Throughout all simulations, the total energy is conserved to better than $1\%$ (maximum $|\Delta E/E_0| = 7.5\times10^{-3}$), and the total angular momentum to better than $4\times10^{-5}$ in all off-axis runs (maximum $|\Delta L/L_0| = 3.8\times10^{-5}$; Table \ref{tab:sim_suite}). For our simulations, we use the simplified equation of state implemented in \stsm, which consists of ideal gas and radiation pressure contributions \citep{Lombardi_2006, Gaburov2010b}:
\begin{align}
P = \frac{\rho k T}{\mu m_\mathrm{H}} + \frac{a T^4}{3}, \qquad u = \frac{3kT}{2\mu m_\mathrm{H}} + \frac{aT^4}{\rho},    
\end{align}
where $\rho$ is the density, $k$ is the Boltzmann constant, $\mu$ the mean molecular mass, $m_\mathrm{H}$ the hydrogen mass, and $a$ the radiation constant. For each particle, the temperature $T$ is obtained by solving the resulting quartic equation analytically \citep{Lombardi_2006}.

We map the one-dimensional \textsc{mesa} profiles onto three-dimensional SPH representations by distributing particles on a stretchy \gls{hcp} lattice, as described in detail in Appendix A of \citet{Gibson_2025}. By keeping the number density of the particles constant, \stsm automatically assigns particles individual masses. The stars are then relaxed separately to allow them to reach hydrostatic equilibrium \citep{Lombardi_2006, Gaburov2010b}. 

For our simulations, we use the Wendland C4 kernel \citep{Wendland1995}, which has a compact support radius of $2h_i$, where $h_i$ is the adaptive smoothing length of particle $i$. We use the Wendland C4 instead of the commonly used cubic spline kernel \citep{Monaghan1985} because it does not suffer from pairing instability, in which particles clump up into close pairs \citep{Dehnen_2012}, and has yielded a more stable numerical setup in our simulations. 
The Wendland C4 kernel requires a sufficiently large neighbor number $N_\mathrm{neigh}$ to achieve high accuracy \citep{Dehnen_2012}. We therefore set the parameter \texttt{nnopt} = 100, yielding $N_\mathrm{neigh}\approx140$. The smoothing length $h_i$ is adjusted during the run to keep the target value of $N_\mathrm{neigh}$. 

The density profile of the relaxed star is compared to the original \mesa profile to test whether relaxation was successful, as described in \autoref{app:relax}. Relaxation runs that fail this check are repeated with adjusted relaxation parameters. The final snapshot of a successful relaxation run is used as the initial condition for the collision.

We then place the relaxed stars on marginally parabolic orbits with an eccentricity $e\approx1$, a relative velocity at infinity of $v_\infty = 10$ km s$^{-1}$ and an initial separation of $d_\mathrm{init} = 110\,\mathrm{R}_\odot$, a distance at which tidal effects between the stars are negligible at the start of the simulation. 
The value of $v_\infty$ is chosen following  \citet{Ballone_2023} and corresponds to the velocity dispersion in young massive star clusters \citep[e.g.,][]{PortegiesZwart2010}.

We define an effective impact parameter $\xi = r_p /(R_1+R_2)$,  where  $R_1$ and $R_2$ are the stellar radii, and $r_p$ is the distance between the two stars at periastron. We explore two values of $\xi{}$: head-on collisions, so $\xi =0$, and off-axis collisions at $\xi = 0.2$.

\subsection{Determining Mass Loss}

To determine the amount of unbound material, we apply the following procedure to every simulation snapshot. For each SPH particle $i$, we compute the specific energy
\begin{align}\label{eq:energy_crit}
e_i = \frac{1}{2}v_i^2 + u_i - \frac{GM_{\mathrm{enc},i}}{d_{i,c}}
\end{align}
with respect to the highest-density particle $c$ of each star, where $v_i$ is the particle velocity in the rest frame of $c$, $u_i$ is the specific internal energy, $M_{\mathrm{enc},i}$ is the mass enclosed within distance $d_{i,c}$ from $c$. A particle is considered unbound if $e_i>0$ with respect to both stellar density centers.
To avoid falsely classifying shock-heated material near the center of the merger remnant as unbound, we define an inner radius $r_\mathrm{inner}$ around each density center, within which the internal energy term is omitted, and boundedness is evaluated using only the specific mechanical energy $e_i = \tfrac{1}{2}v_i^2 -GM_{\mathrm{enc},i}/d_{i,c}$ (see Appendix~\ref{app:rinner}).
The total unbound mass fraction $f_L=M_\mathrm{unb}/M_\mathrm{tot}$ is then defined as the fraction of the total system mass for which $e_i>0$ with respect to both stars. In the following, we refer to material as \textit{mechanically} unbound if it is unbound considering only kinetic and potential energy terms, omitting $u$.

\section{Results}\label{sec:results}

\begin{figure*}[t!]
    \centering
    \includegraphics[width=\textwidth]{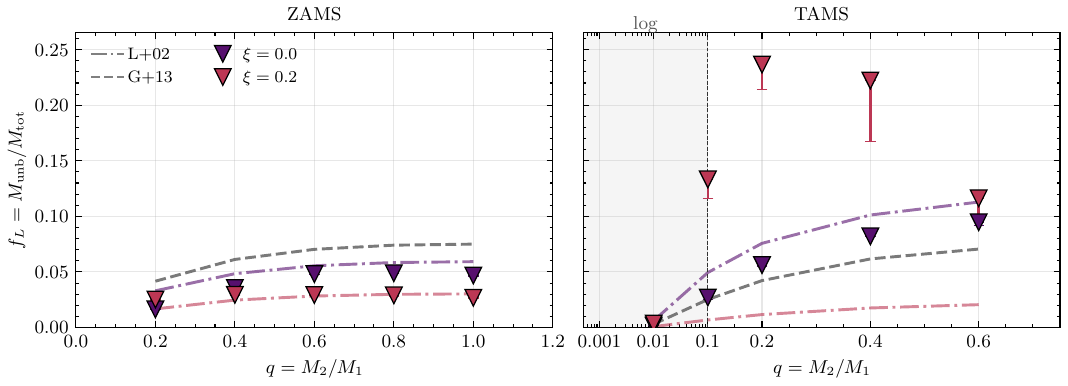}
    \caption{Unbound mass fraction $f_L$ as a function of mass ratio $q$ for collisions with a $60\,\mathrm{M}_\odot$ primary at \gls{ZAMS} (left panel) and \gls{TAMS} (right panel). Simulation results are shown with triangle markers, with different colors indicating head-on ($\xi =0.0$) and off-axis ($\xi =0.2$) collisions. The marker shows $f_L$ obtained from the full energy criterion, and the lower end of the attached error bar indicates only mechanically unbound mass. 
    Dash-dotted lines show analytical mass-loss prescriptions of \citet{Lombardi_2002}, colored depending on $\xi$, and dashed lines that of \citet{Glebbeek_2013}, both defined in Section \ref{sec:discussion:ML_pres}. The $q$ axis of the right panel is logarithmic below $q=0.1$ (shaded region) and linear above.
    }
    \label{fig:ZAMS_TAMS_results}
\end{figure*}

\subsection{Collisions at ZAMS}
The left-hand panel of Figure \ref{fig:ZAMS_TAMS_results} shows the unbound mass fraction $f_L$ as a function of mass ratio $q$ for our simulations involving \gls{ZAMS} primaries. The markers show $f_L$ according to the full energy criterion (Equation~\ref{eq:energy_crit}), and the lower end of each error bar shows the mechanically unbound mass. For the \gls{ZAMS}-primary collisions, the two criteria agree. We find that $f_L$ stays below 5\% of the total mass for all runs, regardless of the impact parameter $\xi{}$. Within the investigated range of  $\xi$, all stars merge after the first encounter, and $f_L$ settles quickly afterwards. Head-on collisions generally show higher values of $f_L$ than the off-axis collisions, but the difference is minimal. For the head-on collisions, $f_L$ increases with $q$, except for $q = 1.0$. This is not the case for off-axis collisions, which show no general trend with $q$. 

\subsection{Collisions at TAMS}
The collisions involving \gls{TAMS} primaries show a qualitatively different mass-loss behavior.
In the right-hand panel of Figure~\ref{fig:ZAMS_TAMS_results}, we show the final unbound mass fractions $f_L$ for the \gls{TAMS}-primary collisions. Mass loss appears to be generally larger than for the \gls{ZAMS}-primary collisions for a given mass ratio. This can easily be understood in terms of binding energy: the more extended, loosely bound envelope of a TAMS primary is easier to eject than that of a less evolved star.

The \gls{TAMS}-primary head-on collisions exhibit a similar trend with $q$ as the \gls{ZAMS}-primary head-on collisions. However, this is not the case for the off-axis collisions with $\xi = 0.2$. Instead of increasing with $q$, $f_L$ peaks at $q=0.2$ and decreases for larger mass ratios. Additionally, for $0.1\leq q \leq0.4$, mass loss is considerably higher if $\xi{}=0.2$ than for the head-on case. The highest mass loss of $f_\mathrm{L} \approx 0.24$ is reached for the collision involving a relatively low-mass companion at $q=0.2$ with an impact parameter $\xi = 0.2$, while the lowest mass loss is reached for $q=0.01$ at the same impact parameter. For the head-on collision, the full energy and the mechanical energy criteria agree, but not for the off-axis collisions. The largest difference of $\approx5\%$ arises for the off-axis collision at $q=0.4$.

\begin{figure*}
    \centering
    
    \includegraphics[width=\textwidth]{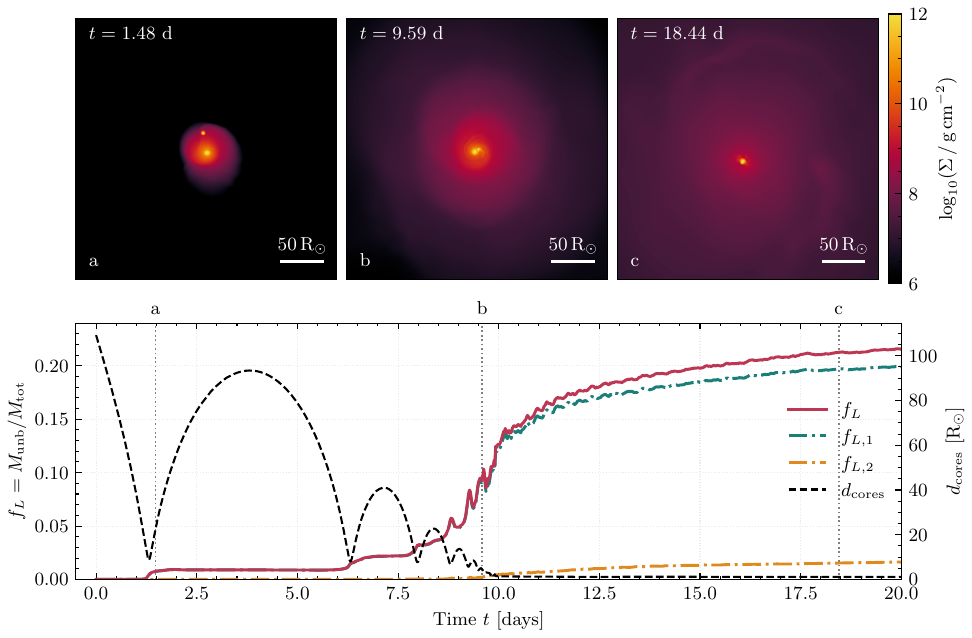}

    \caption{Evolution of the \gls{TAMS}-primary collision with $q=0.2$, $\xi=0.2$.
    \emph{Top:} Surface density $\Sigma$ projected along the $z$-axis, showing key moments of the collision, marked by dotted lines in the lower panel. Panel (a) shows the first close encounter at $t=1.48$ days, Panel (b) shows the two cores immediately before coalescence at $t=9.59$ days, and Panel (c) shows the merger remnant at $t = 18.44$ days, during the slow mass loss phase. 
    \emph{Bottom:} Unbound mass fraction $f_L$ (solid line, left axis) and distance between the two cores $d_\mathrm{cores}$ (dashed line, right axis) as functions of time, truncated at 20 days. Each close encounter, marked by a minimum of $d_\mathrm{cores}$, causes a step-wise increase in $f_L$. After coalescence at $t\approx10$ days, $f_L$ continues to rise slowly. The individual contributions to mass loss per star, $f_{L,\mathrm{1}}$ and $f_{L,\mathrm{2}}$, are shown with dash-dotted lines. The fraction $f_{L,\mathrm{1}}$ gives the main contribution to $f_L$, and $f_{L,\mathrm{2}}$ only increases after coalescence.}
    
    \label{fig:f_L_vs_t}
\end{figure*}

To better understand what triggers this mass loss, the bottom panel of Figure~\ref{fig:f_L_vs_t} shows the temporal evolution of $f_L$ for the collisions involving the \gls{TAMS} primary with $q=0.2$ at $\xi = 0.2$.
Alongside $f_L$, we show the evolution of the distance between the highest-density regions of each star, $d_\mathrm{cores}$. 

We clearly see a correspondence between the local peaks of mass loss and the periastron passages of the captured companion. 
For the off-axis collisions ($\xi = 0.2$), the fastest increase of the mass loss rate happens during the final inspiral before coalescence, 
defined as the encounter after which $d_\mathrm{cores}$ does not change anymore. 

However, a further, post-coalescence mass loss phase can be observed for $t>10$ days, during which mass loss is seemingly not driven by close encounters. During this phase, $f_L$ accumulates slowly instead of step-wise as before. We discuss a possible explanation for this behavior in Section~\ref{sec:discussion}. This post-coalescence mass loss is not observable for the head-on collision ($\xi = 0.0$). Here, $f_L$ rapidly increases at coalescence, but settles to a constant value afterwards (Appendix~\ref{app:headon}, Figure~\ref{fig:f_L_vs_t_headon}).

To determine from which star the unbound mass originates, we split the unbound mass fraction $f_L$ into contributions $f_{L,\mathrm{1}}$ from the primary and $f_{L,\mathrm{2}}$ from the secondary, such that $f_L = f_{L,\mathrm{1}} + f_{L,\mathrm{2}}$. Figure~\ref{fig:f_L_vs_t} illustrates that for the \gls{TAMS}-primary collision at $q=0.2$ and $\xi=0.2$, during the encounter-driven mass loss phase, only material from the primary is unbound. As the coalescence of the two stars disrupts the secondary, it begins losing mass over time as well. 
At the end of the simulation, the total mass lost by the primary amounts to $M_\mathrm{unb,1} \approx 15.3$ \msun, while the secondary loses $M_\mathrm{unb,2} \approx 1.4$ \msun.

The significantly higher mass-loss fractions for off-axis \gls{TAMS}-primary collisions suggest that existing prescriptions substantially underestimate mass loss for evolved primaries at non-zero impact parameters.

\subsection{Structure of the Bound Remnant}\label{sec:results:remstructure}

\begin{figure*}
    \centering
    \includegraphics[width=\textwidth]{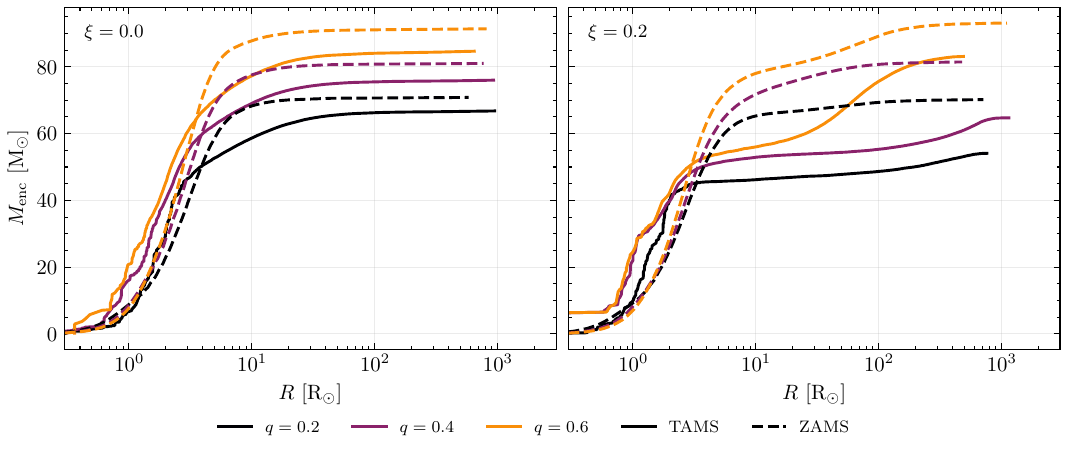}
    \caption{Enclosed bound mass $M_\mathrm{enc}$ as a function of radius $R$ for the merger remnants of head-on ($\xi = 0$, left panel) and off-axis ($\xi = 0.2$, right panel) collisions at $q=0.2$, $0.4$, and $0.6$. Solid lines show TAMS-primary and dashed lines ZAMS-primary collisions; colors indicate the mass ratio $q$. 
    }
    \label{fig:EnclosedMassAll}
\end{figure*}

To show how bound mass is distributed in the collision remnants, we plot the total enclosed mass of bound material $M_\mathrm{enc}$ as a function of radius $R$ in Figure \ref{fig:EnclosedMassAll} for $q=0.2$, $0.4$, and $0.6$. The value of $M_\mathrm{enc}$ at the largest radii equals the total bound mass of the remnant. All profiles are taken at the final simulation snapshots.
The left panel shows the profiles of head-on collisions. The remnants of \gls{ZAMS}-primary collisions stay compact, reaching a plateau of $M_\mathrm{enc}$ within the inner $10$ -- $30\,\mathrm{R}_\odot$, depending on mass ratio $q$. Remnants of \gls{TAMS}-primary collisions, on the other hand, show more extended envelopes, holding a larger share of the bound mass at large radii, with $M_\mathrm{enc}$ plateauing at $\approx 100\,\mathrm{R}_\odot$.

For off-axis collisions in the right panel, the $M_\mathrm{enc}$ profiles of \gls{ZAMS}-primary remnants at $q = 0.2$ and $0.4$ behave similarly to the head-on case, but their plateaus in $M_\mathrm{enc}$ are only reached between $\approx100$ and $\approx300\,\mathrm{R}_\odot$. For $q=0.6$, however, after the initial turn-off at $\approx10\,\mathrm{R}_\odot$, $M_\mathrm{enc}$ rises again, such that $\approx13\,\mathrm{M}_\odot$ are situated between $30$ -- $400\,\mathrm{R}_\odot$. The same rise in $M_\mathrm{enc}$ at outer radii can also be observed in the profiles of \gls{TAMS}-primary collision remnants, and the effect is more noticeable for increasing $q$. Here $M_\mathrm{enc}$ does not level off, but keeps rising beyond $10\,\mathrm{R}_\odot$ by $\approx8$, $12$ and $30\,\mathrm{M}_\odot$ for $q=0.2$, $0.4$ and $0.6$, respectively.

The rise of $M_\mathrm{enc}$ at outer radii may indicate that the remnant envelopes have not fully settled yet. Furthermore, marginally bound material may be lost in the following evolution of the remnant if these mass shells were to expand. Generally, the $M_\mathrm{enc}$ plateaus of \gls{ZAMS}-primary collision remnants are situated at higher $M_\mathrm{enc}$ compared to the corresponding \gls{TAMS}-primary collisions, an effect of greater mass loss in the latter. 

\subsection{Rotation}

\begin{figure*}
    \centering
    \includegraphics[width=\textwidth]{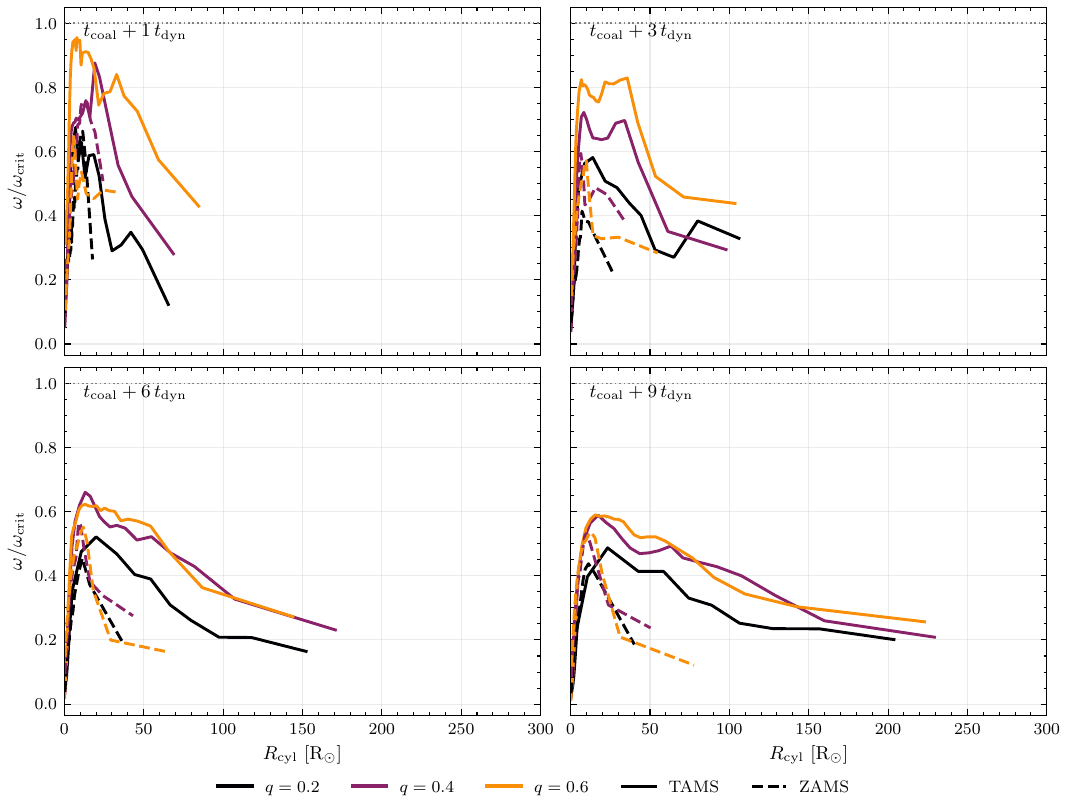}
    \caption{Ratio between the angular velocity $\omega$ and the critical angular velocity, $\omega/\omega_\mathrm{crit}$, as a function of cylindrical radius $R_\mathrm{cyl}$. Profiles are shown at $1$, $3$, $6$ and $9$ dynamical timescales $\,t_\mathrm{dyn}$ after coalescence $t_\mathrm{coal}$ for off-axis ($\xi=0.2$) collisions. $t_\mathrm{dyn}$ is taken at $t_\mathrm{coal}$. Solid lines show \gls{TAMS}-primary and dashed lines \gls{ZAMS}-primary collisions, with different colors indicating the mass ratio $q$. The dotted line marks break-up rotation ($\omega=\omega_\mathrm{crit}$).
    } 
    \label{fig:Midplane_rot_over_time}
\end{figure*}

Here, we estimate how much angular momentum is transferred to the collision product. Figure \ref{fig:Midplane_rot_over_time} shows radial profiles of the ratio of the angular frequency over the critical angular frequency $\omega/\omega_\mathrm{crit}$ in the mid-plane of the collision, where $\omega$ is the angular frequency of the bound material and $\omega_\mathrm{crit}= [Gm_\mathrm{cyl}(r_\mathrm{cyl})/r_\mathrm{cyl}^3]^{1/2}$ the critical angular frequency. Here, $r_\mathrm{cyl}$ is the cylindrical radius and $m_\mathrm{cyl}$ is the cylindrical mass enclosed within that radius. Only bound particles within 5\% of the maximum distance from the merger plane are considered as within the mid-plane. The profiles are shown for off-axis collisions with $q = 0.2, 0.4,0.6$, comparing \gls{TAMS}-primary and \gls{ZAMS}-primary collisions at different times from the time of coalescence $t_\mathrm{coal}$, in units of the dynamical timescale $t_\mathrm{dyn}=[R_{99}^3/GM_{99}]^{1/2}$. Here, $M_{99}$ is 99\% of the total bound mass and $R_{99}$ the radius enclosing it. We use these quantities rather than the total mass and the maximum radius as they are not easily skewed by a few outlying particles. For each collision, we evaluate $t_\mathrm{dyn}$ at $t_\mathrm{coal}$. One $t_\mathrm{dyn}$ after coalescence, the inner regions of the remnants rotate rapidly, with a sharp fall-off with radius. The remnants of \gls{TAMS}-primary collisions rotate more rapidly, increasing with mass ratio $q$, and closer to break-up than the corresponding \gls{ZAMS}-primary remnants. At 9 $t_\mathrm{dyn}$ after coalescence, the remnants have expanded and spun down to values well below critical rotation, with the \gls{TAMS}-primary remnants at $q=0.4$ and $0.6$ reaching a peak of $\omega/\omega_\mathrm{crit}\approx0.6$. 
Rotation plays an important role for the further evolution of the remnant, as angular momentum transport between the rapidly rotating core and the envelope may lead to further expansion and facilitate mass loss. 

\begin{figure*}
    \centering
    \includegraphics[width=\textwidth]{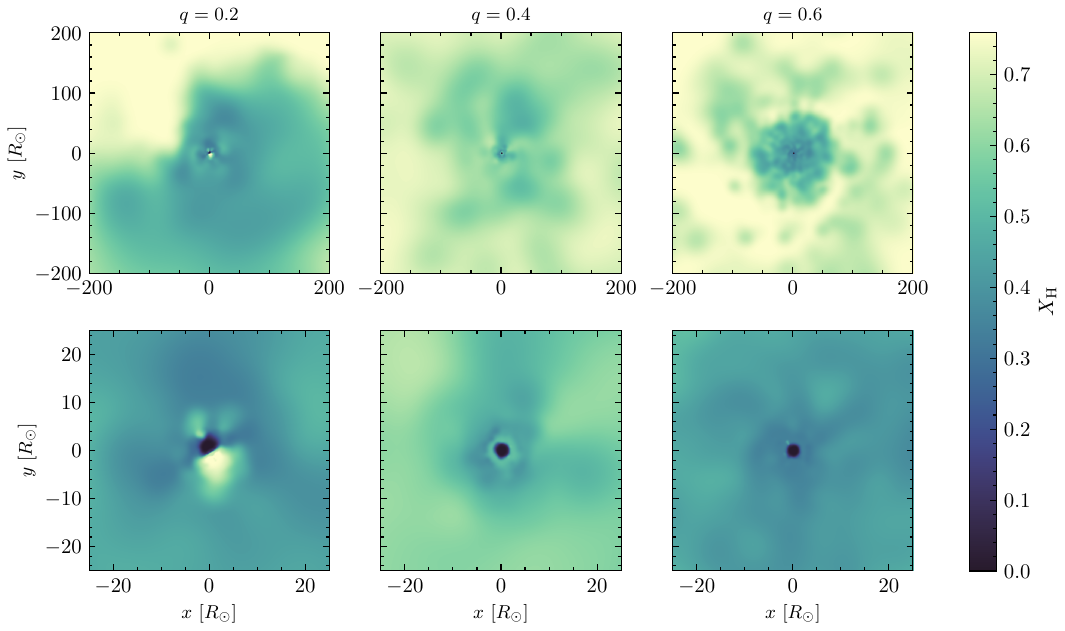}
    \caption{Equatorial slices ($x$--$y$ plane) of the hydrogen mass fraction $X_H$ in the remnants of the off-axis ($\xi = 0.2$) \gls{TAMS}-primary collision at $q=0.2$, $0.4$, and $0.6$. The bottom row shows zoomed-in regions (central $\pm25\,\mathrm{R}_\odot$) of the top row ($\pm200\,\mathrm{R}_\odot$). 
    }
    \label{fig:XH_maps_TAMS_xi02}
\end{figure*}

\begin{figure*}
    \centering
    \includegraphics[width=\textwidth]{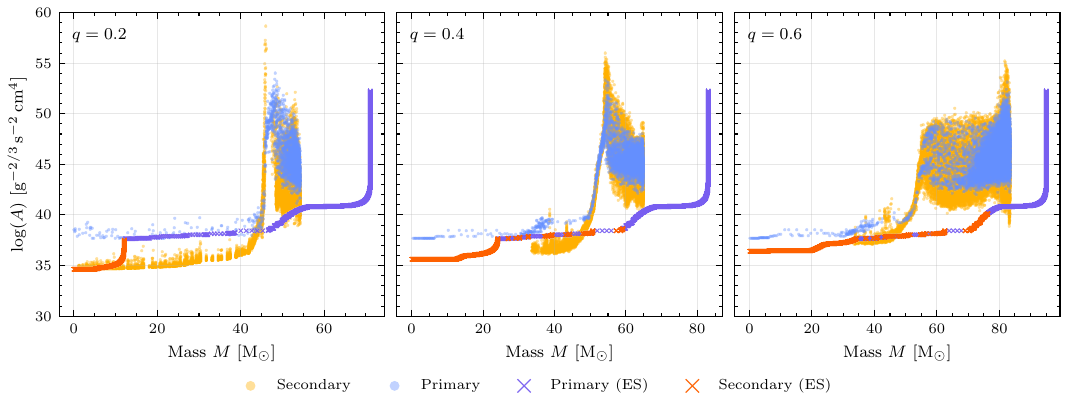}
    \caption{Profiles of the entropic variable $A$ (Equation ~\ref{eq:entropicA}) as a function of enclosed mass $M$ for the remnants of the off-axis ($\xi=0.2$) \gls{TAMS}-primary collisions with $q=0.2$, $0.4$ and $0.6$ (left, middle, and right panel). Dots show the SPH particles in the collision remnants, compared to $A$ of the SPH particles in the initial stars, sorted by increasing $A$, represented by crosses. Colors differentiate particles originating from the primary and the secondary.  
    }
    \label{fig:logA_plots_TAMS}
\end{figure*}

\subsection{Mixing}

To trace how the collisions redistribute material from the individual stars, we assign each particle in the initial \gls{SPH} stars a hydrogen mass fraction $X_\mathrm{H}$ according to its mass coordinate in the star, based on the initial \mesa profiles. Each particle keeps its initial value of $X_\mathrm{H}$ throughout the simulation, so changes in the composition of the remnant reflect only how material from the two stars is redistributed. In Figure~\ref{fig:XH_maps_TAMS_xi02} we show slices of the final simulation snapshot in the collision plane, $z=0$, for the off-axis \gls{TAMS}-primary collisions. 

For $q=0.4$ and $0.6$, the remnant core is hydrogen depleted $(X_\mathrm{H}\approx 0)$ and the distribution of $X_\mathrm{H}$ is close to axisymmetric.  Additionally, for $q=0.6$, the region between core and envelope ($\lesssim 80\,\mathrm{R}_\odot$) is less hydrogen-rich than for $q=0.4$. The remnant at $q=0.2$ looks qualitatively different: it shows non-axisymmetric structures in the distribution of $X_\mathrm{H}$ on larger scales, and its inner $\approx 6\,\mathrm{R}_\odot$ contain two distinct regions of hydrogen-rich $(X_\mathrm{H}\gtrsim 0.7)$ and hydrogen-depleted material.  

While the composition maps in Figure~\ref{fig:XH_maps_TAMS_xi02} can show where material ends up in the remnant, they cannot explain why. In the absence of shocks, material in a stellar merger is expected to settle in order of
increasing entropy \citep[entropy sorting, ES;][]{Lombardi1996, Lombardi_2002, Gaburov2008, Heller2025},
which would allow the structure of the remnant to be predicted from its
progenitors alone. To test this, we calculate the entropic variable \citep{Gaburov2008}
\begin{equation}\label{eq:entropicA}
    A = \frac{\beta P_\mathrm{tot}}{\rho^{5/3}}\exp{\left[\frac{8}{3}(1-\beta)/\beta\right]}
\end{equation}
for each SPH particle both in the initial stars and in the final remnant. Here, $P_\mathrm{tot}=P_\mathrm{gas}+P_\mathrm{rad}$ refers to the total pressure, accounting for ideal gas and radiation pressure, $\rho$ is the gas density, and $\beta=P_\mathrm{gas}/P_\mathrm{tot}$ the ratio between ideal gas and total pressure.
We obtain a simple remnant structure prediction by sorting the initial particles by increasing $A$. Our method is very simplified and exact only in absence of shocks and for a constant $\mu$ or a purely ideal gas. 
We refer to \citet{Gaburov2008} for a more sophisticated entropy sorting algorithm. 
Figure~\ref{fig:logA_plots_TAMS} compares our prediction with the actual distribution of bound particles for our off-axis ($\xi=0.2$) \gls{TAMS}-primary collisions.

Across all mass ratios, sorting by $A$ predicts the secondary to make up the center of the remnant, which is not what we find. For $q=0.4$ and $0.6$, the core consists entirely of material coming from the primary, while particles of the secondary remain at mass coordinate above $\approx35$ $\mathrm{M}_\odot$. This matches the hydrogen-depleted core of Figure~\ref{fig:XH_maps_TAMS_xi02}, which is simply the former core of the TAMS primary. For $q=0.2$, material from both primary and secondary star sinks to the center, although at different values of $A$. 
The hydrogen-rich material in the inner region of this remnant in Figure \ref{fig:XH_maps_TAMS_xi02} is therefore material from the secondary. The difference in $A$ between primary and secondary decreases with increasing $q$. The mismatch between sorting by $A$ and the actual $A$-distribution is possibly a combination of shock heating and our simplified sorting approach. A comparison with the full procedure of \citet{Gaburov2008} is left for future work.

\section{Discussion}\label{sec:discussion}

The collisions presented in Section~\ref{sec:results} show that the mass loss in off-axis collisions with evolved \gls{TAMS} primaries is significantly enhanced compared to %of 
\gls{ZAMS}-primary collisions. This has strong implications for dynamical $N$-body simulations of star clusters, which either neglect collisional mass loss or rely on analytical prescriptions. In the following, we test how analytical mass-loss prescriptions compare to our results, investigate whether the machine learning predictor \textsc{collAIder} \citep{Prieto2026} may serve as an alternative to such prescriptions, and discuss what mechanisms could drive the enhanced mass loss observed in our collisions.

\subsection{Comparison with Mass-Loss Prescriptions}\label{sec:discussion:ML_pres}

Direct $N$-body star cluster simulations treat mass loss from stellar collisions either through a sticky-sphere approach, assuming mass conservation, or use fitting formulae that have been calibrated on \gls{SPH} collision simulations. The functional form of these formulae is motivated by an energy argument \citep[see][Sect.~3.3]{Schneider_2025}, in which a fraction of the orbital energy of the stars before the collision is used to unbind part of the total mass. This is analogous to the $\alpha$-formalism \citep{Webbink_1984} applied in common-envelope evolution \citep{Paczynski_1976, Ivanova_2013, Roepke_DeMarco_2023}.  

The most commonly used fitting formulae are those of \citet{Lombardi_2002} and \citet{Glebbeek_2013}. The formula by \citet{Lombardi_2002} was derived from \gls{SPH} simulations of low-mass main-sequence star collisions and accounts for the mass ratio, periastron separation $r_p$ and the structure of the stars:

\begin{align}\label{eq:Lombardi+2002}
    f_L=c_1 \frac{q}{(1+q)^2} \frac{R_{1,0.86}+R_{2,0.86}}{R_{1,0.5}+R_{2,0.5}+c_2 r_p}
\end{align}
with $c_1 = 0.157$ and $c_2 = 1.8$. $R_{i,0.86}$ and $R_{i,0.5}$ are the radii of star 1 and star 2 enclosing 86\% and 50\% of the stellar mass, respectively. 

In a more recent set of head-on collisions involving primaries with masses ranging from $5-40$ $\mathrm{M}_\odot$ at different mass ratios and evolutionary stages, \citet{Glebbeek_2013} found that a reasonable description of the mass loss observed in their runs is given by a simpler fit

\begin{align}\label{eq:Glebbeek+2013}
    f_L=C \frac{q}{(1+q)^2}
\end{align}
with $C = 0.3$.

In Figure~\ref{fig:ZAMS_TAMS_results}, we compare our mass-loss results with the values predicted by Equations \ref{eq:Lombardi+2002} and \ref{eq:Glebbeek+2013}. For the \gls{ZAMS}-primary collisions, we find that our results for $f_L$ consistently lie below the predicted values of both fitting formulae. The discrepancy is larger for Equation~\ref{eq:Glebbeek+2013}, and it cannot describe the off-axis collisions, since Equation~\ref{eq:Glebbeek+2013} does not consider the periastron separation. However, since mass loss is generally low in these cases, the prescriptions still provide a reasonable upper limit of our results.

For collisions involving the \gls{TAMS} primaries, we find relatively good agreement between the head-on collisions and Equation~\ref{eq:Lombardi+2002}, consistent with \citet{Ballone_2023}. As for the \gls{ZAMS}-primary collisions, Equation \ref{eq:Glebbeek+2013} overpredicts the mass loss. However, both formulae substantially underpredict the mass loss of the off-axis \gls{TAMS}-primary collisions by up to a factor of $\approx20$ at $q=0.2$. Furthermore, $f_L$ is predicted to increase with $q$, regardless of $\xi$, whereas the off-axis \gls{TAMS}-primary collisions do not show this trend. For these, $f_L$ peaks at $q=0.2$ and decreases with $q$.

This behavior cannot be described by any formula of the form $q/(1+q)^2$, indicating that the mass-loss predictions based on the classical energy argument cannot fully capture the physics of the off-axis \gls{TAMS}-primary collisions. As described in Section \ref{sec:results}, the main qualitative difference between head-on and off-axis \gls{TAMS}-primary collisions is that the latter undergo multiple close encounters prior to the final coalescence of the two cores, accumulating mass loss through progressive envelope heating, followed by gradual mass loss after coalescence. These mechanisms are absent in head-on \gls{TAMS}-primary collisions and all \gls{ZAMS}-primary collisions. 

\subsection{Comparison with Machine Learning Predictors}

\begin{figure}[tbp]
    \centering
    \includegraphics[width=\columnwidth]{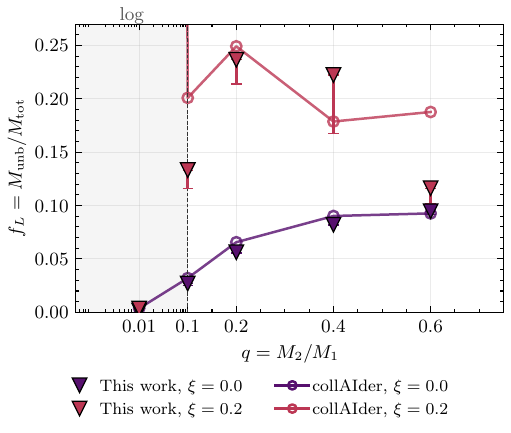}
    \caption{Unbound mass fraction $f_L$ as a function of mass ratio $q$ for collisions with a $60\,\mathrm{M}_\odot$ \gls{TAMS} primary. The results of our simulations (triangles) are shown alongside values predicted by \textsc{collAIder} \citep[open circles;][]{Prieto2026}. Colors indicate head-on ($\xi=0.0$) and off-axis ($\xi=0.2$) collisions. For our simulations, the marker gives $f_L$ for the full energy criterion at the end of the run, and the lower end of the error bar gives the mechanically unbound mass only, the quantity predicted by \textsc{collAIder}. The $q$ axis is logarithmic below $q=0.1$ (shaded region) and linear above.
    }
    \label{fig:fL_CollaAIder}
\end{figure}

As different mechanisms may play a role in creating high mass loss fractions in off-axis collisions with evolved stars, finding a new analytical mass-loss prescription that captures all relevant physics may prove difficult. A potential alternative to such prescriptions may be the \textsc{collAIder} package \citep{Prieto2026}, which has been trained on a set of 27,720 SPH simulations using \stsm, with the goal of predicting stellar collision outcomes and remnant masses. Therefore, we investigate how its predictions compare to our \gls{TAMS}-primary mass loss results in Figure~\ref{fig:fL_CollaAIder}. Since \textsc{collAIder} only accounts for mechanically unbound material, the comparison should be made with our mechanically unbound mass loss fractions, indicated by the lower end of the error bars. 

While the mass loss of head-on collisions $(\xi=0.0)$ is accurately described by \textsc{collAIder} within $\sim1\%$, the match between result and prediction is not as good for off-axis collisions $(\xi=0.2)$. For $q=0.2$ and $0.4$, \textsc{collAIder} slightly overpredicts the high mechanical mass loss we find, but for $q=0.1$ and $0.6$ it predicts significantly higher mass loss. For $q=0.01$, \textsc{collAIder} predicts an unphysical value of $f_L\approx12$.
There are several reasons that might create a mismatch between \textsc{collAIder} predictions and our results. As mentioned in Section~\ref{sec:results:remstructure}, the collision at $q=0.6$ shows a large fraction of mass in the extended envelope, which may be lost in the further evolution of the remnant, suggesting that $f_L$ may be underestimated at the end of our simulation. Another important aspect is that the training set of \textsc{collAIder} has been run at a lower resolution with 10,000 particles per star, a factor of $\sim89$ lower compared to our \gls{TAMS}-primary model. However, this may also indicate that for $q=0.2$ and $0.4$, high mass loss fractions are insensitive to resolution, albeit this comparison should be done with additional high-resolution simulations, especially with primary masses outside the training grid.

\subsection{Driving Mechanisms of Mass Loss}\label{sec:discussion:MLMechanisms}

\begin{figure}
    \centering
    \includegraphics[width=\columnwidth]{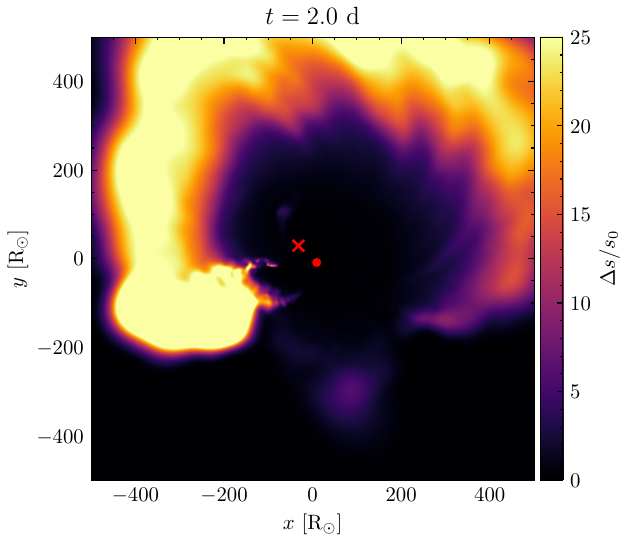}
    \caption{Equatorial ($x$--$y$) slice of the fractional entropy gain $\Delta s/s_0$ (Equation~\ref{eq:spec_entr}) at the first encounter of the \gls{TAMS}-primary collision with $q=0.2$, $\xi =0.2$. The red dot indicates the center of the primary and the red cross marks the center of the secondary. The plunge-in of the secondary leaves behind a wake of strongly shocked material, which is immediately lost from the system.}
    \label{fig:EncounterShocks}
\end{figure}

To understand what differentiates mass loss in off-axis \gls{TAMS}-primary collisions from other collisions, we investigate the two phases of mass loss (i.e., the fast inspiral and the late mass loss) separately. In Figure~\ref{fig:EncounterShocks}, we show an equatorial slice of the first encounter of the off-axis \gls{TAMS}-primary collision with $q = 0.2$. Colors indicate the fractional gain in entropy, $\Delta s /s_0$ with $s_0 = s(t=0)$, illustrating regions of shocked material. For the specific entropy, we use
\begin{align}\label{eq:spec_entr}
    s(P, \rho)=\frac{k_B}{\mu m_{\mathrm{H}}} \ln \left[\frac{T^{3 / 2}}{\rho}\right]+\frac{4 a T^3}{3 \rho},
\end{align}
as used by \citet{Lau2022a}.

\begin{figure}
    \centering
    \includegraphics[width=\columnwidth]{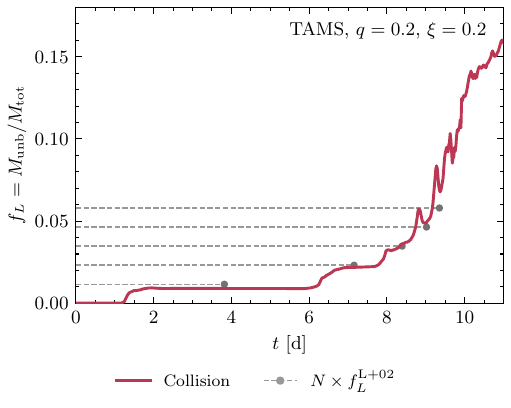}
    \caption{Unbound mass fraction $f_L$ (solid line) during the first $11$ days of the \gls{TAMS}-primary collision with $q=0.2$ and $\xi=0.2$. Grey dots and dashed lines show multiples $N\times f_L^\mathrm{L+02}$ of the mass loss predicted by \citet{Lombardi_2002} for a single collision with these parameters, where $N$ is the number of close encounters so far. Dots are placed at the apocenter between encounters. The unbound mass increases in steps at each close encounter, with a size comparable to the prediction of \citet{Lombardi_2002} for the first four encounters.}
    \label{fig:N_Lombardi}
\end{figure}

The first plunge-in of the secondary into the primary's envelope creates strong shocks, increasing the shocked material's entropy by more than 20 times its initial value, and dynamically ejecting it. The mass lost in this first and also subsequent encounters is compared to multiples of the value predicted by Eq.~\ref{eq:Lombardi+2002}
in Fig.~\ref{fig:N_Lombardi}. For the first four close encounters, the prediction agrees with the cumulative mass loss from these encounters. Only at subsequent encounters the agreement breaks, as orbital decay rapidly proceeds and repeated close encounters progressively heat material before it escapes the system. Coalescence itself at $t_\mathrm{coal}\approx10$ days efficiently unbinds material, leading to a steep increase in $f_L$. The comparison in Figure~\ref{fig:N_Lombardi}, alongside the agreement of Equation~\ref{eq:Lombardi+2002}, implies that analytical mass-loss prescriptions of the form $q/(1+q)^2$ work only well in the context of single encounters, or if shocked material had time to leave the system before the next encounter.

% \begin{figure}
%     \centering
%     \includegraphics[width=\columnwidth]{Figures/N_times_Lombardi.pdf}
%     \caption{Unbound mass fraction $f_L$ (solid line) during the first $11$ days of the \gls{TAMS}-primary collision with $q=0.2$ and $\xi=0.2$. Grey dots and dashed lines show multiples $N\times f_L^\mathrm{L+02}$ of the mass loss predicted by \citet{Lombardi_2002} for a single collision with these parameters, where $N$ is the number of close encounters so far. Dots are placed at the apocenter between encounters. The unbound mass increases in steps at each close encounter, with a size comparable to the prediction of \citet{Lombardi_2002} for the first four encounters.}
%     \label{fig:N_Lombardi}
% \end{figure}

\begin{figure*}[p]
    \centering
    \includegraphics[width=\textwidth]{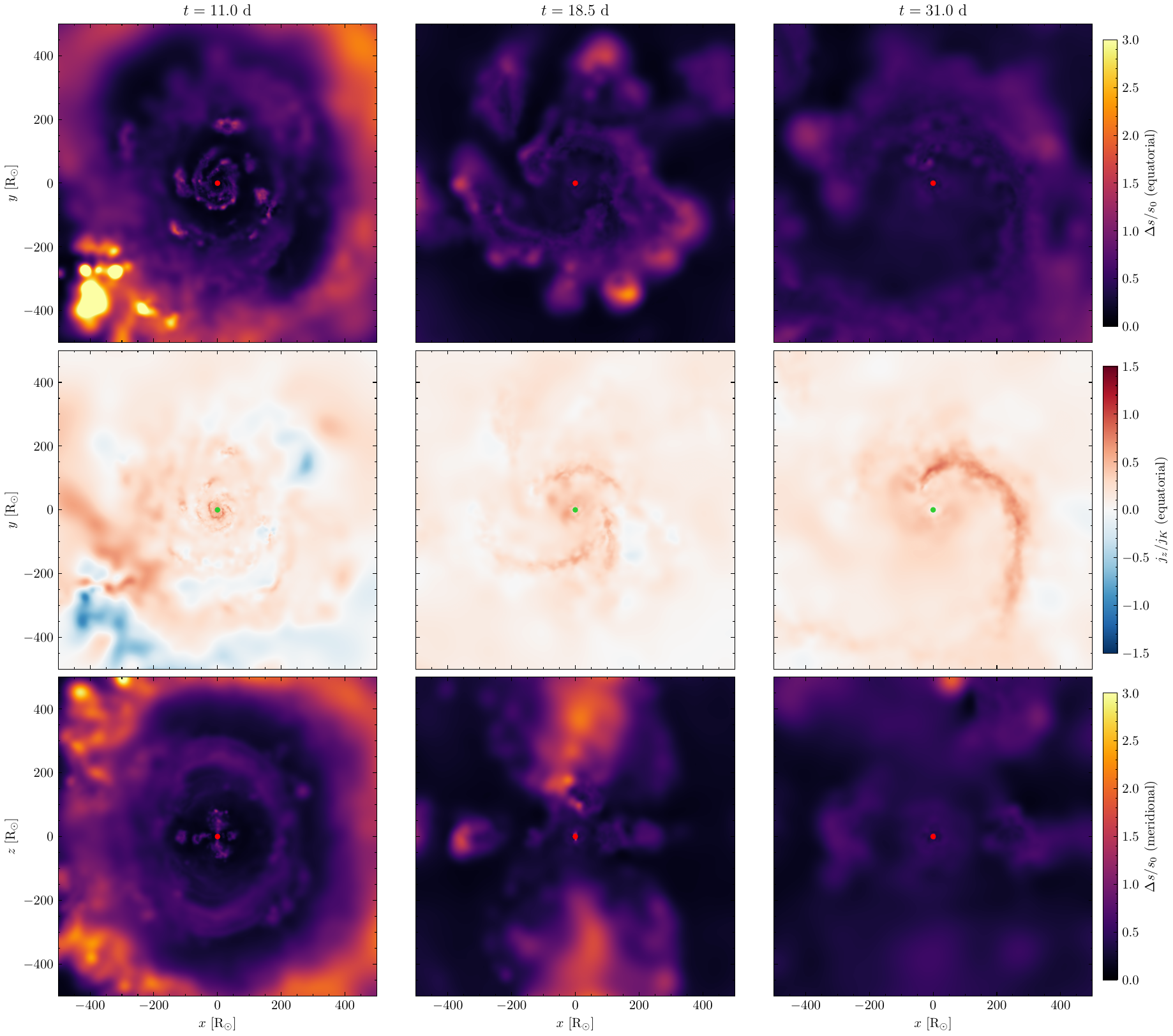}
    \caption{Evolution of the remnant of the \gls{TAMS}-primary collision with $q=0.2$ and $\xi=0.2$ at $t=11.0$, $18.5$ and $31.0$ days (columns). 
    \emph{Top:} equatorial ($x$--$y$) slices of the fractional entropy gain $\Delta s/s_0$ (Equation~\ref{eq:spec_entr}). 
    \emph{Middle:} equatorial slices of the specific angular momentum $j_z$, normalized by the Keplerian value $j_K$.
    \emph{Bottom:} meridional ($x$--$z$) slices of $\Delta s/s_0$.
    The dot marks the center of the remnant.}
    \label{fig:Entropy_AngMom_postCoal}
\end{figure*}

After coalescence, mass loss proceeds gradually in a slow phase. To understand by what processes mass is lost in this phase, Figure~\ref{fig:Entropy_AngMom_postCoal} shows equatorial and meridional slices of fractional entropy gain for different times after coalescence in the $q=0.2,\,\xi=0.2$ \gls{TAMS}-primary collision, alongside equatorial slices of specific angular momentum $j_z$, normalized by the Keplerian value $j_K = R_\mathrm{cyl}^2\,[G M(<R_\mathrm{cyl})/R_\mathrm{cyl}^3]^{1/2}$. At $t=11$ days, we see that previous encounters leading to coalescence have induced differential rotation in the remnant and caused shells of shocked material to expand.  The central regions show clear signs of spiral structures carrying angular momentum, which expand over time. These spiral structures are also present in the entropy gain slices, indicating a connection between shocked material and the spiral arms.
Additionally, we find structures of shocked material resembling polar outflows at $t=18.5$ days.

\begin{figure}[t!]
    \centering
    \includegraphics[width=\columnwidth]{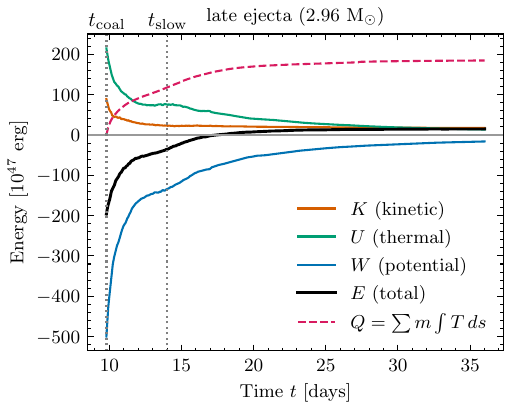}
    \caption{Energy budget of the late ejecta ($2.96\,\mathrm{M}_\odot$) of the \gls{TAMS}-primary collision with $q=0.2$ and $\xi=0.2$, defined as material that is bound for $t < t_\mathrm{slow}$ but ends up unbound at the end of the simulation. The kinetic ($K$), thermal ($U$), potential ($W$), and total energy ($E$), are shown as a function of time alongside the heat $Q$ (dashed line). The dotted lines mark the time of coalescence $t_\mathrm{coal}$ and the onset of the slow mass loss phase $t_\mathrm{slow}$. The total energy rises from negative to positive values as the material becomes unbound, while both $K$ and $U$ decrease.}
    \label{fig:LateEjectaEnergy}
\end{figure}

We present the kinetic, thermal, potential, and total energy of late ejecta in Figure~\ref{fig:LateEjectaEnergy}, alongside the heat $Q = \sum m\int Tds$. We define late ejecta as all material that becomes unbound after $t_\mathrm{slow}=14$ days, but is bound before that, and we consider the total energies of the whole group of particles. From the moment of coalescence $t_\mathrm{coal}$, the thermal energy drops while the potential energy becomes less negative. The envelope cools while expanding, thus converting thermal energy $U$ into mechanical work, and lifting the gas out of the potential well. At the same time, the kinetic energy $K$ initially decreases, before leveling off at $t\approx14$ days. By construction, the total energy $E$ of this group rises from negative to positive values. The heat $Q$ increases over several days after coalescence, indicating continuous entropy generation, possibly originating from spiral shocks of wound-up material in the envelope (Figure~\ref{fig:Entropy_AngMom_postCoal}). 
The gradual mass loss phase may thus be driven by a combination of rotation lowering the effective potential, angular momentum transport between core and envelope, and internal heating from shocks. The heating counteracts the cooling of the expanding envelope, thereby maintaining its thermal pressure support and sustaining the expansion.

\begin{figure}[t!]
    \centering
    \includegraphics[width=\columnwidth]{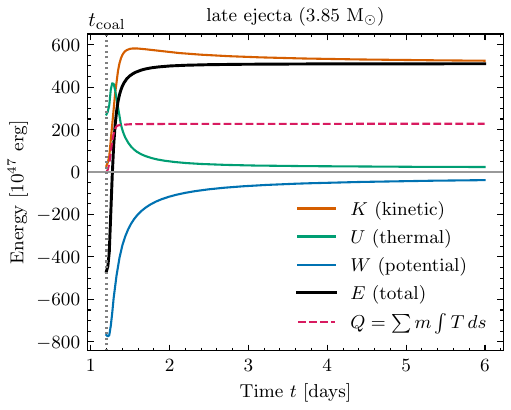}
    \caption{Energy budget of material ejected after coalescence ($3.85\,\mathrm{M}_\odot$) at $t\approx1.2$ days in the \gls{TAMS}-primary collision with $q=0.2$ and $\xi=0.0$. The kinetic ($K$), thermal ($U$), potential ($W$), and total energy ($E$), are shown as a function of time alongside the heat $Q$ (dashed line). The time of coalescence, $t_\mathrm{coal}$ is marked with a dotted line.}
    \label{fig:LateEjectaEnergy_headon}
\end{figure}

For comparison, Figure~\ref{fig:LateEjectaEnergy_headon} shows the energy budget of all material ejected after coalescence at $t\approx1.2$ days for the head-on \gls{TAMS}-primary collision at $q=0.2$. For this collision, we did not find any signs of continuous mass loss after coalescence. The heat $Q$ shows a plateau within $\approx$ 0.2 days of coalescence and $E$ crosses zero shortly after $t_\mathrm{coal}$, leveling off at $\approx500\times10^{47}$ erg.  
Thus, extended entropy generation seems to be a feature of the off-axis collision, alongside the post-coalescence mass loss phase.

Our off-axis \gls{TAMS}-primary collisions bear similarities with the problem of common-envelope evolution, where a companion star plunges into the extended envelope of a more evolved primary star, depositing orbital energy and angular momentum, followed by a slower, thermal-timescale inspiral. The initial plunge-in itself may dynamically eject parts of the common envelope, and the deposition of thermal energy into the envelope during the slow inspiral may further unbind mass \citep[e.g.,][]{Ivanova_2013, Roepke_DeMarco_2023}. While we observe an initial plunge-in our simulations, it is followed by repeated encounters of the two stars, each ejecting mass. A slow inspiral phase is not present in our simulations. Instead, gradual mass loss occurs after coalescence. A feature both our collisions and common-envelope simulations share is the formation of spiral structures \citep[e.g.][]{Ohlmann2016, Sand2020} caused by the inspiralling companion, associated with spiral shocks. Figures \ref{fig:Entropy_AngMom_postCoal} and \ref{fig:LateEjectaEnergy} suggest that spiral shocks help sustain the expansion and gradual mass loss observed in our runs. 
Our simulations are adiabatic, and we neither include energy loss by radiative diffusion, nor internal energy gain by recombination. These two processes are highly relevant for common-envelope evolution: \citet{Lau2025} found that including radiation transport roughly halves the amount of mass ejected in their simulations, whereas including recombination energy instead increases the amount of unbound mass \citep{Sand2020, Lau2022b}. For their simulations involving a $12$ \msun red-supergiant donor, \citet{Lau2022b} find that including recombination can approximately double the unbound envelope fraction, from $0.30$ to $0.62$.

Recent studies suggest that high mass loss fractions are not only present in collisions within our mass range, but also a feature of collisions involving extremely massive stars $(\gtrsim10^3\,\mathrm{M}_\odot)$. \citet{Roman-Garza2026} model the inspiral of  companions with $q<0.1$ into extremely massive stars, using the 1D code \mesa. They find that the inspiral and associated energy deposition induces pulsations in the primary, which may end up unbinding $\sim10$--$30\%$ of the total mass. 

\section{Summary and Conclusion}\label{sec:conclusion}

The outcomes of stellar collisions are one of the main open questions in star cluster dynamics, because they are crucial to explaining many processes (e.g., blue straggler formation, intermediate-mass black hole growth), but they are still poorly understood, especially at large masses. Here, we ran high-resolution
SPH simulations of collisions between a $60\,\mathrm{M}_\odot$ primary and a secondary with 
$0.01 \leq q \leq 0.6$ for \gls{TAMS}-primaries and $0.2 \leq q \leq 1$ for \gls{ZAMS}-primaries. We aim to investigate the influence of the primary's evolutionary stage, mass ratio $q$, and impact parameter $\xi$ on the mass lost in stellar collisions. We find that collisions involving primary stars at \gls{TAMS} show very different mass loss compared to those in \gls{ZAMS}-primary collisions. In \gls{ZAMS}-primary collisions, less than $\approx5\%$ of the total mass is unbound, comparable to existing mass-loss prescriptions. For an off-axis ($\xi=0.2$) collision of a \gls{TAMS} primary with a low-mass companion ($q=0.2$), up to $\approx24\%$ ($\approx21\%$ counting only mechanically unbound material) can be unbound. 
Our main results can be summarized as follows.
\begin{itemize}
    \item Off-axis collisions of \gls{TAMS} primaries with relatively low-mass companions ($0.1 \leq q\leq0.4$) show greatly enhanced mass loss (up to 24\% of the total mass) compared to head-on collisions and \gls{ZAMS}-primary collisions. This happens because a relatively low-mass, off-axis companion undergoes several periastron passages before fully merging with the primary. Each passage of the secondary through the primary's envelope triggers a burst of mass loss.
    \item Commonly used analytical mass-loss prescriptions \citep{Lombardi_2002,Glebbeek_2013} cannot capture this enhanced mass loss and its trend with $q$, but give a reasonable description of \gls{ZAMS}-primary and \gls{TAMS}-primary head-on collisions.
    \item We trace the mass loss in off-axis \gls{TAMS}-primary collisions to the stars undergoing multiple close encounters before coalescence, each unbinding mass, and a gradual mass loss phase following coalescence. This second phase likely stems from envelope expansion sustained by shock heating and rotational support.
    \item Off-axis \gls{TAMS}-primary collision remnants have large extended envelopes and can rotate close to critical rotation directly after coalescence, but spin down over time to up to $\sim$60\% in inner regions.
    \item A comparison of \gls{TAMS}-primary collisions with the machine learning predictions of \textsc{collAIder} shows agreement for head-on collisions at all $q$. For off-axis collisions the agreement holds for $q=0.2$ and $0.4$, but not for $q=0.01,\,0.1,\,0.6$. It may offer an alternative to mass-loss prescriptions in $N$-body star cluster codes. 
\end{itemize}

These results are relevant for dense star clusters, where collisions occur over a range of evolutionary stages and impact parameters. In the runaway collision channel for the formation of very massive stars and intermediate-mass black holes, a primary star repeatedly collides with lower-mass companions \citep{PortegiesZwart1999, PortegiesZwart_2004}. If our high mass loss found at $q\approx0.1$--$0.4$ holds in general, it may indicate that especially in the early stages of the runaway collision, growth by collisions may be less efficient than previously assumed. This would also affect the formation of black holes in the pair-instability mass gap \citep{diCarlo_2020,Costa_2022,Ballone_2023}. $N$-body codes should thus account for collisional mass loss and use prescriptions that take into account the primary's evolutionary stage and the geometry of the collision.

Our simulations are adiabatic, and do not consider the effects of recombination or radiative transport, which have been shown to reduce \citep{Lau2025} or increase the mass ejected in common envelope simulations \citep{Sand2020, Lau2022b}. These processes may therefore have a significant influence on mass loss during the post-coalescence phase of \gls{TAMS}-primary off-axis collisions.
Future work should extend the parameter space to include a wider range of evolutionary stages, impact parameters, primary masses, and mass ratios. The further evolution of the collision products should be studied with 1D stellar evolution codes.

\begin{acknowledgments}
We thank J. Lombardi for helpful comments and for providing assistance with the relaxation procedure. The authors acknowledge financial support from the German Excellence Strategy via the Heidelberg Cluster of Excellence (EXC 2181 - 390900948) STRUCTURES, from the European Research Council for the ERC Advanced grant IMBLACK, under contract no. 101197608 (PI: M. Mapelli), and from the Deutsche Forschungsgemeinschaft (DFG, German Research Foundation) through project number 546850815 (acronym: DoBlack, PI: M. Mapelli). The authors acknowledge support by the state of Baden-Württemberg through bwHPC
and the German Research Foundation (DFG) through grant INST 35/1597-1 FUGG. The authors gratefully acknowledge the data storage service SDS@hd supported by the Ministry of Science, Research and the Arts Baden-Württemberg (MWK) and the German Research Foundation (DFG) through grant INST 35/1803-1 FUGG and INST 35/1804-1 LAGG. The authors thank the Gauss Centre for Supercomputing e.V. (GCS) for providing computing time on the Supercomputer JUPITER at the Jülich Supercomputing Centre via the John von Neumann Institute for Computing. JUPITER is supported by the EuroHPC JU and GCS through funding by the European Commission, the German Federal Ministry of Research, Technology and Space, and the Ministry of Culture and Science of the State of North Rhine-Westphalia.
The stellar profiles used as initial conditions were computed with \textsc{mesa} \citep[r12115;][]{Paxton_2011,Paxton_2013,Paxton_2015,Paxton_2018,Paxton_2019}. The collision simulations were performed with \stsm \citep{Rasio_91_thesis, Gaburov2010b}. We used \textsc{yt} \citep{Turk_2011} for visualizing the simulation outputs, and \textsc{Matplotlib} \citep{Hunter:2007} with the \textsc{CMasher} color maps \citep{van_der_Velden_2020} to produce the figures.

\end{acknowledgments}
\bibliographystyle{aasjournal}
\bibliography{oja_template}

\appendix

\section{Relaxation of MESA profiles}\label{app:relax}

\begin{figure*}
    \centering
    \includegraphics[width=\textwidth]{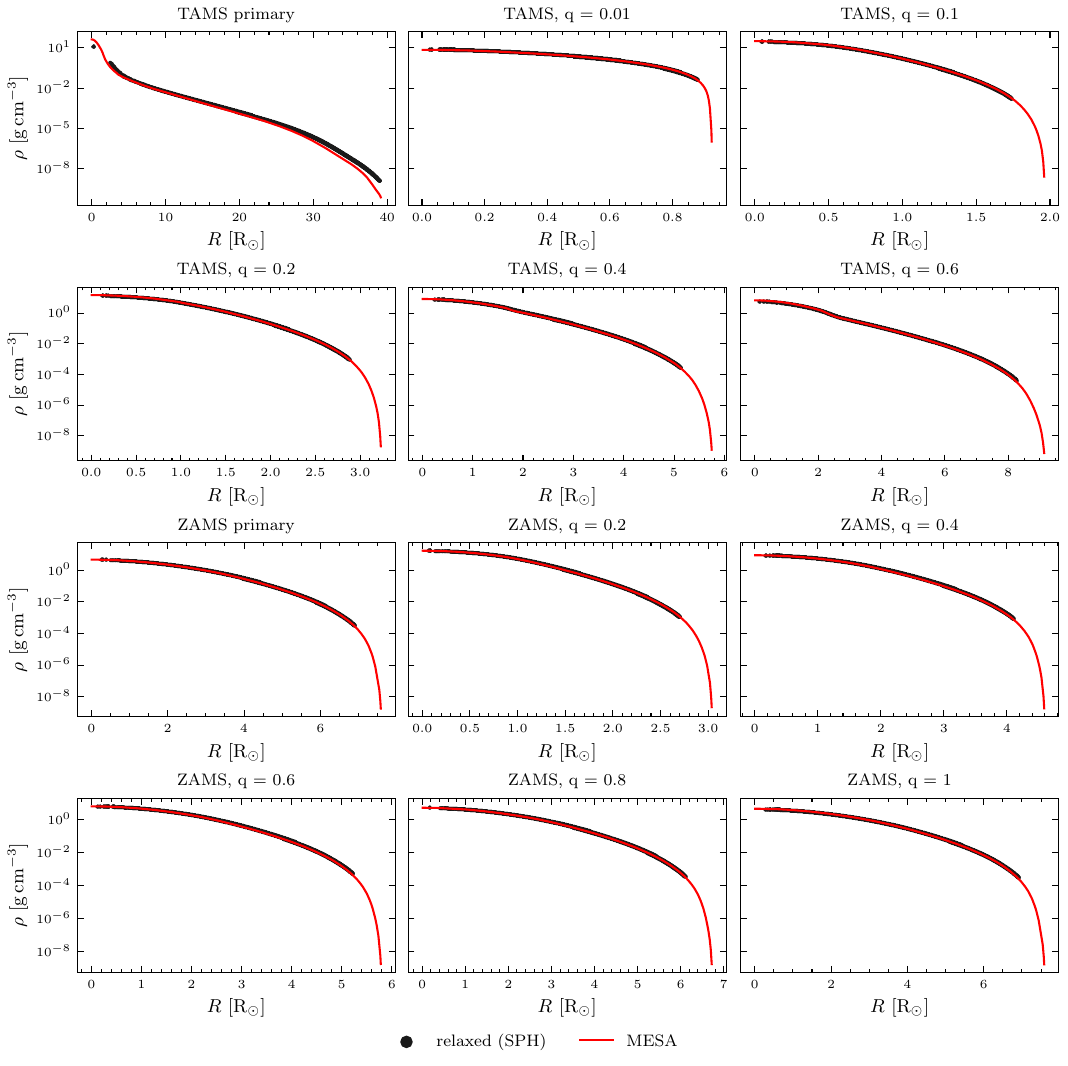}
    \caption{Radial density profiles of the relaxed \gls{SPH} stars (black points) compared to the corresponding \mesa profiles (red lines).}
    \label{fig:Relaxation_Models_MESA_comparison}
\end{figure*}

The process of relaxing \mesa profiles in \stsm is governed mainly by two parameters: \texttt{treloff} and \texttt{trelax}. \texttt{trelax} sets the timescale of the artificial drag force that dampens the oscillations the star undergoes while settling into hydrostatic equilibrium, and \texttt{treloff} sets the time after which the drag force is switched off. For each star, we inspect the star after the relaxation and compare it to the initial \mesa profile to judge whether it was successful. Models which do not pass the inspection are relaxed again with adjusted relaxation parameters. In Figure~\ref{fig:Relaxation_Models_MESA_comparison} we show the density distribution of the SPH particles of the relaxed stars compared to the corresponding \mesa profile.

\section{Mass Loss Criterion}\label{app:rinner}
Within $r_\mathrm{inner}$, boundedness is evaluated using only the specific mechanical energy:
\begin{align}\label{eq:mech_en}
e_i = \frac{1}{2}v_i^2 - \frac{GM_{\mathrm{enc},i}}{d_{i,c}}.
\end{align}
The inner radius $r_\mathrm{inner}$ is determined via an iterative search outward from the density center in steps of $1\%$ of the total  enclosed mass. At each step, we evaluate the unbound mass fraction $f_\mathrm{L}$ using only mechanical energy within $r_\mathrm{inner}$  and the full energy criterion outside. We adopt the smallest  $r_\mathrm{inner}$ at which the gradient
\begin{align}
    \left|\frac{\Delta f_\mathrm{L}}{\Delta \left(M_\mathrm{enc}/M_\mathrm{tot}\right)}\right| < 10^{-3}
\end{align} holds for four consecutive steps, marking the outer edge of the thermally-dominated core region. If no stable plateau is found, $r_\mathrm{inner}$ defaults to $2\,\mathrm{R}_\odot$, and we manually inspect the simulation to find an appropriate radius for the final value of $f_L$.

\section{Overview of the Simulation Suite}

Table~\ref{tab:sim_suite} lists all collision simulations used in this work. Each row gives the mass ratio $q$, the effective impact parameter $\xi$, the numbers of particles $N_1$ and $N_2$ of the primary and secondary, and the final unbound mass fraction $f_L$ from the full energy criterion and from the mechanical energy only (Section~\ref{sec:methods}, Appendix~\ref{app:rinner}).

\begin{table*}
\centering
\footnotesize
\caption{Overview of the simulation suite.}
\label{tab:sim_suite}
\begin{tabular}{cccccccccc}
\hline\hline
Stage & $q$ & $\xi$ & $N_1$ & $N_2$ & $f_L$ (full) & $f_L$ (mech.) & $t_\mathrm{dyn}$ at $t_\mathrm{coal}$ [d] & $|\Delta E/E_0|$ & $|\Delta L/L_0|$ \\
\hline
ZAMS & 0.2 & 0.0 & 149\,946 & 99\,954 & 0.016 & 0.016 & 0.03 & $1.1\times10^{-5}$ & - \\
 & 0.2 & 0.2 & 149\,946 & 99\,954 & 0.025 & 0.024 & 0.09 & $5.7\times10^{-5}$ & $1.6\times10^{-5}$ \\
 & 0.4 & 0.0 & 149\,946 & 99\,954 & 0.036 & 0.035 & 0.06 & $2.3\times10^{-5}$ & - \\
 & 0.4 & 0.2 & 149\,946 & 99\,954 & 0.029 & 0.029 & 0.08 & $1.7\times10^{-4}$ & $3.0\times10^{-7}$ \\
 & 0.6 & 0.0 & 149\,946 & 120\,048 & 0.048 & 0.048 & 0.04 & $2.6\times10^{-5}$ & - \\
 & 0.6 & 0.2 & 149\,946 & 120\,048 & 0.029 & 0.029 & 0.16 & $5.4\times10^{-4}$ & $1.2\times10^{-5}$ \\
 & 0.8 & 0.0 & 149\,946 & 149\,946 & 0.049 & 0.048 & 0.03 & $2.4\times10^{-5}$ & - \\
 & 0.8 & 0.2 & 149\,946 & 149\,946 & 0.029 & 0.028 & 0.23 & $6.1\times10^{-4}$ & $4.6\times10^{-6}$ \\
 & 1.0 & 0.0 & 149\,946 & 149\,946 & 0.047 & 0.046 & 0.06 & $2.8\times10^{-5}$ & - \\
 & 1.0 & 0.2 & 149\,946 & 149\,946 & 0.027 & 0.026 & 1.25 & $7.9\times10^{-4}$ & $3.1\times10^{-6}$ \\
\hline
TAMS & 0.01 & 0.0 & 890\,094 & 99\,954 & 0.002 & 0.002 & 0.21 & $6.3\times10^{-5}$ & - \\
 & 0.01 & 0.2 & 890\,094 & 99\,954 & 0.004 & 0.003 & 0.59 & $6.8\times10^{-3}$ & $6.0\times10^{-6}$ \\
 & 0.1 & 0.0 & 890\,094 & 99\,954 & 0.027 & 0.025 & 0.19 & $2.1\times10^{-5}$ & - \\
 & 0.1 & 0.2 & 890\,094 & 99\,954 & 0.133 & 0.116 & 1.32 & $5.8\times10^{-4}$ & $3.8\times10^{-5}$ \\
 & 0.2 & 0.0 & 890\,094 & 99\,954 & 0.056 & 0.055 & 0.18 & $6.5\times10^{-7}$ & - \\
 & 0.2 & 0.2 & 890\,094 & 99\,954 & 0.237 & 0.214 & 0.66 & $3.6\times10^{-3}$ & $2.6\times10^{-5}$ \\
 & 0.4 & 0.0 & 890\,094 & 99\,954 & 0.082 & 0.082 & 0.25 & $4.7\times10^{-5}$ & - \\
 & 0.4 & 0.2 & 890\,094 & 99\,954 & 0.222 & 0.168 & 0.98 & $7.5\times10^{-3}$ & $1.6\times10^{-5}$ \\
 & 0.6 & 0.0 & 890\,094 & 149\,946 & 0.095 & 0.092 & 0.10 & $3.5\times10^{-5}$ & - \\
 & 0.6 & 0.2 & 890\,094 & 149\,946 & 0.116 & 0.101 & 0.89 & $8.1\times10^{-4}$ & $7.9\times10^{-6}$ \\
\hline
\end{tabular}

\vspace{2mm}
\begin{minipage}{0.72\textwidth}
\footnotesize
\textsc{Note.} --- $N_1$ and $N_2$ are the number of particles of the primary and secondary, respectively. $f_L$ (full) is the fractional unbound mass according to the full energy criterion, while $f_L$ (mech.) only considers mechanically unbound material. The dynamical timescale $t_\mathrm{dyn}$ is given at the time of coalescence, $t_\mathrm{coal}$. $|\Delta E/E_0|$ and $|\Delta L/L_0|$ are the relative changes of the total energy and angular momentum throughout the runs. $\Delta L$ is not given for head-on collisions, where $L\approx0$. In two runs, 20 of $\sim10^6$ particles were removed, which has a negligible effect on these quantities.
\end{minipage}
\end{table*}

\section{Mass Loss Evolution of a head-on TAMS collision}\label{app:headon}

\begin{figure*}
    \centering
    
    \includegraphics[width=\textwidth]{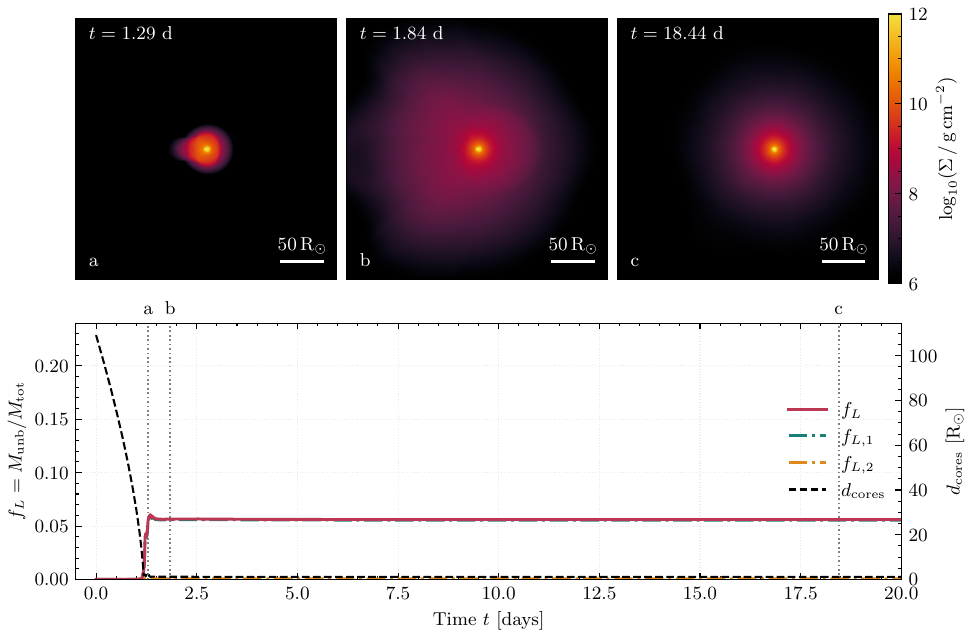}

    \caption{Same as Figure~\ref{fig:f_L_vs_t}, but for the head-on ($\xi=0.0$) \gls{TAMS}-primary collision at $q=0.2$.}
    
    \label{fig:f_L_vs_t_headon}
\end{figure*}

Figure~\ref{fig:f_L_vs_t_headon} shows the mass loss over time for the head-on \gls{TAMS}-primary collision with $q=0.2$ for comparison with Figure~\ref{fig:f_L_vs_t}. Coalescence follows directly after the plunge-in of the secondary into the primary's envelope, unbinding mass in a single step. The unbound mass fraction $f_L$ quickly settles to a constant value after coalescence. In total, the primary loses $M_\mathrm{unb,1}\approx3.94$ \msun, whereas the secondary loses $M_\mathrm{unb,2}\approx0.04$ \msun.

\end{document}